\documentclass[aps,prapplied,twocolumn,superscriptaddress,amsmath,amssymb,floatfix,reprint]{revtex4-2}

\usepackage{graphicx}
\usepackage{bm}
\usepackage[colorlinks=true,linkcolor=blue!60!black,citecolor=blue!60!black,urlcolor=blue!60!black]{hyperref}
\usepackage{xcolor}
\graphicspath{{figures/}}

\newcommand{\Rey}{\mathrm{Re}}
\newcommand{\cv}{CV-HQPINN}
\newcommand{\hq}{HQPINN}

\begin{document}
\raggedbottom

\title{Complex Bloch-sphere encoding enables accurate hybrid quantum-classical reconstruction
of laminar, separated, and turbulent flows from sparse measurements}

\author{Biswanath Barman}
\affiliation{School of Mathematical and Statistical Sciences, Indian Institute of Technology Mandi,
Mandi, Himachal Pradesh 175075, India}
\author{Rajendra K. Ray}
\email{Contact author: rajendra@iitmandi.ac.in}
\affiliation{School of Mathematical and Statistical Sciences, Indian Institute of Technology Mandi,
Mandi, Himachal Pradesh 175075, India}

\makeatletter\let\@date\@empty\makeatother

\begin{abstract}
Hybrid quantum physics-informed neural networks (HQPINNs) combine a variational quantum circuit with a classical
neural network and impose the governing equations on the network output, with the aim of reconstructing physical
fields from limited data. For fluid flows, however, these networks have not yet reached the accuracy that applications
require. We identify a common design choice as the cause: each qubit is encoded by a single rotation angle and measured
only in the Pauli-$Z$ basis, so that its azimuthal phase is neither set by the input nor read out, and the circuit
becomes a low-dimensional bottleneck before the output. Here, we introduce a complex-valued hybrid architecture
(CV-HQPINN) in which complex hidden units set two rotation angles per qubit, the entangled state is read out along all
three axes of the Bloch sphere, and the circuit acts as a residual branch of a complex-valued trunk. As a proof of
concept, we reconstruct three incompressible flows of increasing complexity from sparse measurements. At an equal number
of trainable parameters, the same circuit, and the same training budget, the CV-HQPINN lowers the error of the
single-angle design eightfold for a laminar cylinder wake reconstructed from $0.5\%$ of the space-time samples
(velocity error $0.38\%$), fourfold for six Reynolds-averaged fields of the separated flow over periodic hills (mean
error $0.91\%$, unmeasured driving pressure gradient within $3\%$), and from $3.9\%$ to $1.4\%$ for two-dimensional
turbulence at $\mathrm{Re}=10^{6}$ observed at 10\% of the grid points, where the single-angle network fails to satisfy
the Navier-Stokes equations. The circuit requires six qubits, at most 18 CNOT gates, and three measurement settings,
within the reach of noisy intermediate-scale quantum processors. Such a framework paves the way for hybrid
quantum-classical flow reconstruction in experimental fluid mechanics and data assimilation. The code that reproduces
all results is openly available at \url{https://github.com/BiswanathB/CV-HQPINN}.
\end{abstract}

\maketitle

\section{Introduction}
\label{sec:intro}
Measurements of fluid flows are almost always incomplete. Particle image velocimetry resolves the velocity on a plane
but not the pressure, point probes sample a few locations, and turbulence statistics are available only where a
simulation or an experiment has been run. Turning such data into complete, physically consistent fields is a recurring
task in flow diagnostics, monitoring, and data assimilation. Physics-informed neural networks address it by representing
the flow variables with a neural network and fitting it to the measurements while penalizing the residual of the
governing equations~\cite{lagaris1998,raissi2019pinn,karniadakis2021piml}. They have been used to reconstruct velocity
and pressure from sparse, incomplete, or indirect
observations~\cite{raissi2020hfm,cai2021review,jin2021nsfnets,xu2023practical,barman2026wavelet}, to recover
two-dimensional turbulence from scattered velocity measurements~\cite{parfenyev2024}, and to close averaged equations
with data~\cite{eivazi2022rans,yazdani2024}. The approach is hard to train on multiscale and chaotic problems, because
of the spectral bias of coordinate networks~\cite{rahaman2019,tancik2020fourier,wang2021eigenvector}, unbalanced
gradients among the loss terms~\cite{wang2021gradient}, and the violation of temporal
causality~\cite{wang2024causal,krishnapriyan2021}. Only recently have carefully engineered networks reproduced two- and
three-dimensional turbulence from the equations alone~\cite{wang2025turbulence}.

Variational quantum circuits, also called parametrized quantum circuits or quantum neural networks (QNNs), provide a
different function class~\cite{mitarai2018qcl,benedetti2019pqc,cerezo2021vqa}. When classical data are loaded through
rotation angles, the expectation value of the circuit is a truncated Fourier series in those angles, whose spectrum is
fixed by the encoding~\cite{schuld2021fourier}, and its gradients with respect to the circuit parameters can be
evaluated on hardware by the parameter-shift rule~\cite{mitarai2018qcl,schuld2019gradients}. These properties have
motivated quantum physics-informed neural networks (QPINNs), in which the output of a QNN is constrained by a
differential equation. QPINNs have been formulated in the gate model with differentiable quantum
circuits~\cite{kyriienko2021,markidis2022qpinn}, in hybrid form where a circuit replaces part of a classical
network~\cite{trahan2024,chen2025maxwell,pisnoy2026pinnacle}, and on continuous-variable photonic architectures, where
they have recently been extended from ordinary to partial differential equations~\cite{panichi2026qpinn}. The gains
reported so far are modest and problem dependent: hybrid models of Maxwell's equations needed additional conservation
constraints to avoid trivial solutions~\cite{chen2025maxwell}, and the number of circuit evaluations required for input
derivatives grows quickly when they are taken by parameter shifts~\cite{pisnoy2026pinnacle}. To our knowledge, no
hybrid quantum network has yet reconstructed a separated or a turbulent flow to an accuracy comparable with that of
established physics-informed reconstructions.

Most hybrid designs share three choices. Each qubit receives a single real angle, usually through $R_X$ or $R_Y$; only
Pauli-$Z$ expectations are measured; and the circuit is the last hidden layer, so that every output must be
reconstructed from a handful of numbers between $-1$ and $1$. The azimuthal phase of each qubit is therefore neither
controlled by the input nor observed. Here, we aim to show that this encoding and measurement geometry, rather than the
size of the circuit, limits hybrid quantum physics-informed networks for fluid flows. To achieve this goal, we pair the
circuit with a complex-valued classical network~\cite{hirose2012,trabelsi2018}, building on our earlier observation that
the latent representation strongly affects physics-informed learning~\cite{barman2026wavelet,barman2026physicsformer,barman2026scvpinn}.
A complex hidden unit has two real degrees of freedom, which map onto the two angles that place a qubit on the Bloch
sphere. We read each qubit back along all three axes, return $\langle X\rangle+i\langle Y\rangle$ as a complex feature,
and place the circuit as a residual branch, so that the output depends on both the classical trunk and the entangled
state. We refer to the resulting model as a complex-valued hybrid quantum-classical physics-informed neural network
(\cv) and to the prevailing single-angle, $Z$-read-out design as \hq.

The contributions of this work are threefold. (i) We introduce a two-angle encoding and a three-axis Bloch read-out
that match the two real degrees of freedom of a complex hidden unit, together with a residual placement of the circuit
that removes the read-out bottleneck. (ii) As a proof of concept, we compare the \cv\ with the \hq\ at an equal number
of trainable parameters, the same circuit, and the same training budget on three flows of increasing difficulty, each
corresponding to a practical reconstruction task: a laminar periodic wake recovered, including its unmeasured vorticity,
from $0.5\%$ of the space-time samples; the Reynolds stresses and an unmeasured driving force of the separated flow over
periodic hills recovered from a few thousand points; and two-dimensional Kolmogorov turbulence at $\Rey=10^{6}$
recovered from measurements at a tenth of the grid points. The \cv\ is three to eight times more accurate in every
case, and in the turbulent case it is the only one of the two networks that satisfies the governing equations.
(iii) We quantify the gate count, the number of measurement settings, and the training cost, and show that the circuit
is compatible with noisy intermediate-scale quantum (NISQ) processors~\cite{preskill2018nisq} while every
reconstruction trains in hours on two commodity GPUs.

This work is organized as follows. In Sec.~\ref{sec:arch}, we describe the architecture of the complex-valued hybrid
network: the layered structure, the encoding of the input variables, the variational circuit, the Bloch-sphere
measurement, the baseline, and the scaling of the circuit resources. In Sec.~\ref{sec:pinn}, we merge the network with
the physics-informed formulation, construct the loss function, and describe the evaluation of derivatives and the
training procedure. In Sec.~\ref{sec:results}, we report the results for the three flows and the accuracy obtained for
the training time spent. Section~\ref{sec:discussion} discusses the mechanism and the limitations, and
Sec.~\ref{sec:conclusions} concludes. The hyperparameters are listed in Appendix~\ref{app:hyper}, and the reference
solution of the Kolmogorov flow is described in Appendix~\ref{app:kf}.

\section{Architecture of the complex-valued hybrid network}
\label{sec:arch}
\begin{figure*}[t]
\centering
\includegraphics[width=\textwidth]{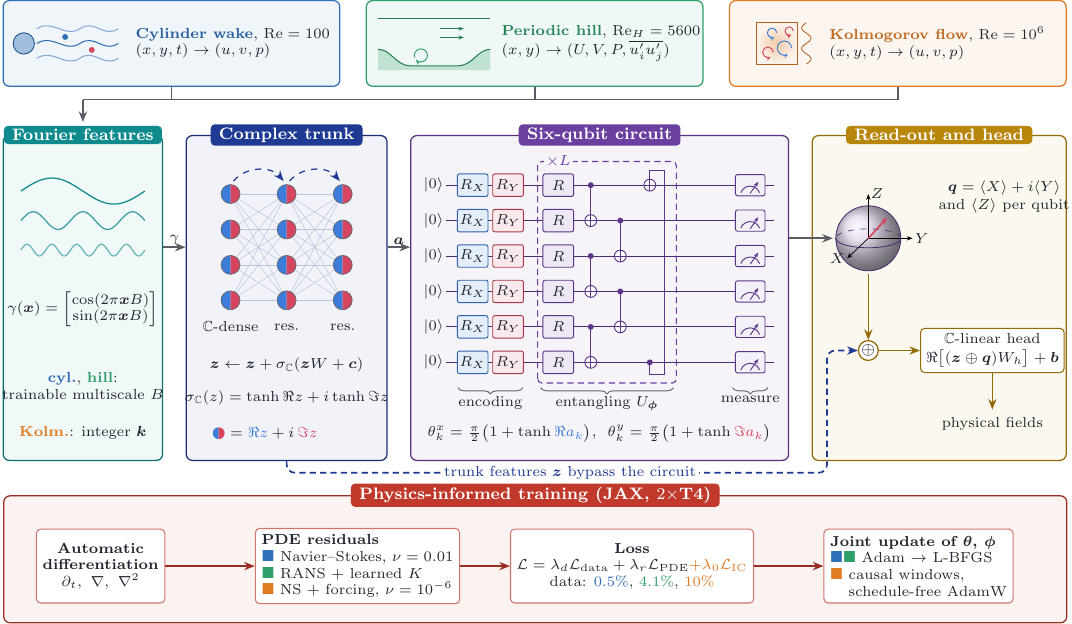}
\caption{Architecture of the \cv. Fourier features of the coordinates enter a complex residual trunk. A complex
projection $\bm a$ of the trunk state sets the $R_X$ and $R_Y$ angles of six qubits; $L$ strongly entangling layers
follow, and each qubit is read out as $\langle X_k\rangle+i\langle Y_k\rangle$ and $\langle Z_k\rangle$. The trunk
features bypass the circuit and are concatenated ($\oplus$) with the read-out before a complex-linear head whose real
part gives the physical fields. Classical ($\bm\theta$) and circuit ($\bm\phi$) parameters are trained jointly.
Case-specific choices are colour coded: cylinder wake (blue), periodic hill (green), Kolmogorov flow (orange).}
\label{fig:arch}
\end{figure*}

\subsection{Layered architecture}
\label{sec:layers}
The \cv\ maps the coordinates $\bm x=(x,y,t)$, or $(x,y)$ for a steady flow, to the flow variables through four stages
(Fig.~\ref{fig:arch}): a Fourier-feature embedding, a complex residual trunk, a variational quantum circuit with
two-angle encoding, and a complex-linear head that receives the trunk state and the circuit read-out together. The
classical parameters $\bm\theta$ and the circuit parameters $\bm\phi$ form the set
$\bm\Theta=\{\bm\theta,\bm\phi\}$ of trainable parameters and are optimized jointly.

\emph{Fourier features.} To counter the spectral bias of coordinate networks~\cite{tancik2020fourier}, the coordinates,
rescaled to $\hat{\bm x}\in[-1,1]^{d}$, are mapped to complex features
\begin{equation}
\bm\gamma(\hat{\bm x})=e^{i\pi\hat{\bm x}B}\in\mathbb C^{m},
\label{eq:rff}
\end{equation}
for the cylinder and the hill, with a trainable frequency matrix $B\in\mathbb R^{d\times m}$ initialized from two
Gaussians of standard deviation 1 and 4~\cite{wang2021eigenvector}; the cosine and the sine of each frequency thus form
the real and imaginary parts of one complex input. For the doubly periodic Kolmogorov flow we use fixed integer wave
vectors $\bm k_j$,
$\bm\gamma=[\cos(2\pi\bm k_j\cdot\bm x),\sin(2\pi\bm k_j\cdot\bm x),\tilde t,\tilde t^{2}]$, so that periodicity holds
exactly; $\tilde t\in[-1,1]$ is the local time in the current time window.

\emph{Complex residual trunk.} A complex dense layer maps the features to $\bm z\in\mathbb C^{w}$, followed by two
residual blocks~\cite{he2016resnet}
\begin{equation}
\bm z\leftarrow\bm z+\sigma_{\mathbb C}(\bm z W+\bm c),\qquad \sigma_{\mathbb C}(z)=\tanh(\Re z)+i\tanh(\Im z),
\label{eq:trunk}
\end{equation}
with $W\in\mathbb C^{w\times w}$ and $\bm c\in\mathbb C^{w}$. The split activation is not holomorphic but is smooth, so
the second derivatives in the viscous term are well defined~\cite{hirose2012,trabelsi2018}. A single complex weight can
rotate the phase of a Fourier mode as well as scale it.

\subsection{Encoding of the input variables}
\label{sec:encoding}
A complex projection of the trunk state, $\bm a=\bm zW_q+\bm b_q\in\mathbb C^{n}$ with $n=6$ qubits, sets two angles per
qubit,
\begin{equation}
\theta^{x}_k=\tfrac{\pi}{2}\big[1+\tanh(\Re a_k)\big],\qquad \theta^{y}_k=\tfrac{\pi}{2}\big[1+\tanh(\Im a_k)\big],
\label{eq:angles}
\end{equation}
which enter the product state
$|\psi_0(\bm x)\rangle=\bigotimes_{k=1}^{n}R_Y(\theta^{y}_k)R_X(\theta^{x}_k)|0\rangle$. The Bloch vector of qubit $k$
before entanglement is
\begin{equation}
\bm r_k=\big(\cos\theta^{x}_k\sin\theta^{y}_k,\;-\sin\theta^{x}_k,\;\cos\theta^{x}_k\cos\theta^{y}_k\big),
\label{eq:bloch}
\end{equation}
so that the real and imaginary parts of each complex unit fix, respectively, the latitude about the $x$ axis and the
rotation about the $y$ axis of its qubit. For $\theta^{x}_k,\theta^{y}_k\in(0,\pi)$ the encoded states cover an open
hemisphere of the Bloch sphere. The single-angle encoding $R_Y(\theta_k)|0\rangle$ of the \hq, by contrast, gives
$\bm r_k=(\sin\theta_k,0,\cos\theta_k)$, a one-dimensional arc in the $x$-$z$ plane on which the $y$ component of every
qubit vanishes.

\subsection{Variational quantum circuit}
\label{sec:circuit}
The encoded state is processed by $L$ strongly entangling layers~\cite{schuld2020circuit},
\begin{equation}
|\psi(\bm x)\rangle=U(\bm\phi)|\psi_0(\bm x)\rangle,\qquad
U(\bm\phi)=\prod_{l=1}^{L}C_{r_l}\bigotimes_{k=1}^{n}\mathrm{Rot}(\bm\phi_{lk}),
\label{eq:circuit}
\end{equation}
where $\mathrm{Rot}(\bm\phi_{lk})=R_Z(\phi^{(3)}_{lk})R_Y(\phi^{(2)}_{lk})R_Z(\phi^{(1)}_{lk})$ is a general single-qubit
rotation and $C_{r}$ is a ring of $n$ CNOT gates, the control on qubit $k$ and the target on qubit $k+r\pmod n$, with
range $r_l=1+[(l-1)\bmod(n-1)]$. The circuit has $3nL$ trainable parameters, 36 for $L=2$ and 54 for $L=3$. The input
enters only through the encoding, so that $U(\bm\phi)$ is independent of $\bm x$; the circuit parameters are
initialized from a normal distribution with standard deviation $0.1$, so that $U$ is close to the identity at the start
of training.

\subsection{Measurement and read-out}
\label{sec:readout}
For every qubit we evaluate the expectations of the three Pauli operators and combine the transverse components into
one complex feature,
\begin{equation}
q_k=\langle X_k\rangle+i\langle Y_k\rangle=2\langle\psi|\sigma^{-}_k|\psi\rangle,\qquad
\zeta_k=\langle Z_k\rangle,
\label{eq:readout}
\end{equation}
with $\sigma^{-}_k=|0\rangle\langle1|_k$. The head acts on the trunk and the circuit features together,
\begin{equation}
\mathcal N_{\bm\Theta}(\bm x)=\Re\!\big[(\bm z\oplus\bm q\oplus\bm\zeta)\,W_h\big]+\bm b,
\label{eq:head}
\end{equation}
with complex $W_h$, where $\oplus$ denotes concatenation. The circuit therefore acts as a residual quantum layer: the
trunk features bypass it, and every output depends on the entangled state through $\bm q$ and $\bm\zeta$. Because the
measurement basis is the same for all qubits, the $3n$ expectations require only three measurement settings,
$X^{\otimes n}$, $Y^{\otimes n}$, and $Z^{\otimes n}$.

\subsection{Baseline}
\label{sec:baseline}
The baseline \hq\ is the hybrid design that prevails in the
literature~\cite{kyriienko2021,trahan2024,chen2025maxwell}. It shares the Fourier features and the variational circuit of
the \cv. Its trunk is real, its last hidden layer is projected onto six angles that enter single $R_Y$ rotations, and a
linear head acts on the six $\langle Z_k\rangle$ alone. The two networks thus differ only in the three ingredients
introduced above: complex hidden units, two-angle encoding with three-axis read-out, and the residual placement of the
circuit. The real width of the \hq\ was chosen to match the number of trainable parameters of the \cv\
(Table~\ref{tab:setup}). Both networks use the same data, collocation points, loss, optimizer schedule, iteration
budget, random seed, and output-layer initialization.

\subsection{Scaling complexity and hardware requirements}
\label{sec:hardware}
The circuit is modest by present standards. The encoding uses $2n=12$ single-qubit rotations; each strongly entangling
layer adds $n$ general rotations and $n$ CNOT gates, so the circuits used here contain 12 (cylinder, Kolmogorov) or 18
(hill) CNOT gates on six qubits, with a two-qubit depth of $nL$ in the worst case. On hardware, each expectation in
Eq.~\eqref{eq:readout} would be estimated from $N_s$ shots with a statistical error of order $N_s^{-1/2}$. The input
derivatives that enter the residual would be obtained from the derivatives of the circuit output with respect to the
$m_a$ encoding angles, combined with the classical chain rule; by the parameter-shift rule~\cite{schuld2019gradients}
the first derivatives require $2m_a$ and the second derivatives of order $4m_a^{2}$ shifted circuit evaluations per
point and measurement setting. With $m_a=12$ for the \cv\ and $m_a=6$ for the \hq, the two-angle encoding is roughly
four times more expensive per point on hardware, a cost that grows rapidly with derivative
order~\cite{pisnoy2026pinnacle}. In the exact statevector simulation used here, the forward pass of the circuit is one
$2^{n}\times2^{n}=64\times64$ complex product per point, and the cost is dominated by the classical derivatives of the
residual (Sec.~\ref{sec:training}).

\section{Physics-informed training of the CV-HQPINN}
\label{sec:pinn}
\subsection{Merging the hybrid network with the governing equations}
\label{sec:equations}
We seek the velocity $\bm u=(u,v)$ and pressure $p$ of an incompressible flow governed by
\begin{equation}
\partial_t\bm u+(\bm u\cdot\nabla)\bm u+\nabla p-\nu\nabla^{2}\bm u-\bm f=0,\qquad \nabla\cdot\bm u=0,
\label{eq:ns}
\end{equation}
from labelled samples $\{(\bm x_j,\bm y_j)\}_{j=1}^{N_d}$. For the periodic hill we solve the steady Reynolds-averaged
equations
\begin{align}
U\partial_x U+V\partial_y U+\partial_x P-\nu\nabla^{2}U&\nonumber\\
{}+\partial_x\overline{u'u'}+\partial_y\overline{u'v'}-K&=0,\nonumber\\
U\partial_x V+V\partial_y V+\partial_y P-\nu\nabla^{2}V&\nonumber\\
{}+\partial_x\overline{u'v'}+\partial_y\overline{v'v'}&=0,
\label{eq:rans}
\end{align}
with $\partial_xU+\partial_yV=0$. The three Reynolds stresses are outputs of the network rather than modelled
quantities, and the constant streamwise pressure gradient $K$ that drives the periodic channel is learned together with
the network parameters. The output of Eq.~\eqref{eq:head} is interpreted as the standardized flow variables,
$\bm y=\bm\mu+\bm s\odot\mathcal N_{\bm\Theta}$, where $\bm\mu$ and $\bm s$ are the mean and standard deviation of the
labelled data, and the residuals are evaluated on the dimensional fields.

\subsection{Construction of the loss function}
\label{sec:loss}
The data term measures the misfit at the labelled samples,
\begin{equation}
\mathcal L_{\mathrm{data}}=\frac{1}{N_d}\sum_{j=1}^{N_d}\big\|\mathcal N_{\bm\Theta}(\bm x_j)-\hat{\bm y}_j\big\|^{2},
\label{eq:ldata}
\end{equation}
where $\hat{\bm y}_j=(\bm y_j-\bm\mu)\oslash\bm s$. The physics term penalizes the residual $\bm r$ of
Eq.~\eqref{eq:ns} or Eq.~\eqref{eq:rans} at $N_r$ unlabelled collocation points,
\begin{equation}
\mathcal L_{\mathrm{PDE}}=\frac{1}{N_r}\sum_{i=1}^{N_r}\big\|\bm r(\bm x^{r}_i)\big\|^{2},
\label{eq:lpde}
\end{equation}
where $\bm r$ collects the momentum and continuity residuals and the collocation points are redrawn at every optimizer
step. For the cylinder and the hill the total loss is
\begin{equation}
\mathcal L=\lambda_{d}\mathcal L_{\mathrm{data}}+\lambda_{r}\mathcal L_{\mathrm{PDE}},\qquad \lambda_d=\lambda_r=1.
\label{eq:loss}
\end{equation}
Periodicity of the hill and the no-slip condition on its walls are not imposed as separate terms; they are enforced
through the labelled data and the residual on the fluid grid points.

For the Kolmogorov flow, the interval $[0,2]$ is split into $N_w=20$ time windows of length $0.1$, following
Ref.~\cite{wang2025turbulence}. In window $n$, starting at $t_n$, an initial-condition term ties the network to the
prediction $\bm u^{(n-1)}$ of the previous window,
\begin{equation}
\mathcal L_{\mathrm{IC}}=\frac{1}{N_0}\sum_{i=1}^{N_0}\big\|\bm u(\bm x_i,t_n)-\bm u^{(n-1)}(\bm x_i,t_n)\big\|^{2},
\label{eq:lic}
\end{equation}
with $\bm u^{(0)}$ the initial field. To respect temporal causality, the residual of each window is divided into
$M=16$ sub-intervals with losses $\mathcal L_{\mathrm{PDE},i}$ and weights~\cite{wang2024causal}
\begin{equation}
w_i=\exp\Big(-\varepsilon\sum_{j<i}\mathcal L_{\mathrm{PDE},j}\Big),\qquad \varepsilon=1,
\label{eq:causal}
\end{equation}
which are not differentiated. The total loss of a window is
\begin{equation}
\mathcal L=\lambda_{0}\mathcal L_{\mathrm{IC}}+\frac{\lambda_{r}}{M}\sum_{i=1}^{M}w_i\mathcal L_{\mathrm{PDE},i}
+\lambda_{d}\mathcal L_{\mathrm{data}},
\label{eq:losskf}
\end{equation}
where the data term acts on $(u,v)$ only and the weights $\lambda_0,\lambda_r,\lambda_d$ are updated every $10^{3}$
steps so that the gradient norms of the three terms are balanced~\cite{wang2021gradient}. The loss weights of all cases
are listed in Table~\ref{tab:hyper}.

\subsection{Evaluation of derivatives}
\label{sec:derivatives}
The model is implemented in JAX~\cite{jax2018}, and the circuit is simulated exactly as a statevector, without sampling
noise. Because $U(\bm\phi)$ does not depend on the input, it is assembled once per step as a $64\times64$ complex matrix
and applied to all encoded states in a single batched product. The input derivatives in the residual are obtained by
forward-mode automatic differentiation through the classical layers and the simulated circuit. The first and second
derivatives along a coordinate direction $\bm e$ are computed together by nested Jacobian-vector products,
\begin{equation}
\big(\mathcal N,\;\partial_{\bm e}\mathcal N,\;\partial^{2}_{\bm e}\mathcal N\big)
=\mathrm{jvp}\big(\mathrm{jvp}(\mathcal N,\bm e),\bm e\big),
\label{eq:jvp}
\end{equation}
so that only the derivatives entering the equations are formed, rather than the full Hessian; for the hill this
halved the cost of a training step without changing the result. For the Kolmogorov flow the first derivatives are taken
as a forward-mode Jacobian and the Laplacian by Eq.~\eqref{eq:jvp}. No parameter-shift evaluations are required in simulation.

\subsection{Training}
\label{sec:training}
For the cylinder and the hill we train with Adam~\cite{kingma2014} for $2\times10^{4}$ steps, with the learning rate
decaying exponentially from $2\times10^{-3}$ to $2\times10^{-5}$, followed by up to $5\times10^{3}$ iterations of
L-BFGS-B~\cite{liu1989} on a fixed set of 20\,000 (cylinder) or 49\,152 (hill) collocation points. All labelled samples
enter every step. Collocation points are drawn uniformly in the space-time box for the cylinder and from the fluid grid
points for the hill. For the Kolmogorov flow, each window is warm-started by fitting a first-order Taylor extrapolation
of the incoming field (3000 steps in the first window, 1000 afterwards) and then trained for $10^{4}$ steps with
schedule-free AdamW~\cite{defazio2024} at a learning rate of $10^{-3}$ and gradient clipping at unit norm. Data and
collocation batches are sharded across two NVIDIA T4 GPUs with 15~GB of memory each. The settings of the three cases are
summarized in Table~\ref{tab:setup} and the complete hyperparameters in Table~\ref{tab:hyper}.

\begin{table}[!htb]
\caption{Settings of the three cases. Both networks use six qubits, the listed number of circuit layers, and the
same Fourier features and training budget; CV: \cv, complex width; HQ: \hq, real width. Iterations: Adam
plus L-BFGS (cylinder, hill) or 20 windows of $10^{4}$ AdamW steps (Kolmogorov).}
\label{tab:setup}
\begin{ruledtabular}
\begin{tabular}{lccc}
 & Cylinder & Hill & Kolmogorov \\
\hline
Outputs & $u,v,p$ & $U,V,P,\overline{u_i'u_j'}$ & $u,v,p$ \\
Fourier features & $2\times64$ & $2\times32$ & 128 $\bm k$ \\
Circuit layers $L$ & 2 & 3 & 2 \\
Width (CV / HQ) & 80 / 108 & 60 / 80 & 128 / 200 \\
Parameters, CV & 48\,507 & 24\,224 & 134\,779 \\
Parameters, HQ & 52\,395 & 23\,990 & 133\,463 \\
Labelled fraction & 0.5\% & 4.1\% & 10\% \\
Collocation / step & 8192 & 32\,768 & 8192 \\
Iterations & $2.5\times10^{4}$ & $2.5\times10^{4}$ & $2\times10^{5}$ \\
\end{tabular}
\end{ruledtabular}
\end{table}

\section{Results}
\label{sec:results}
Accuracy is measured by the relative $L^{2}$ error over all $N_{\mathrm{ref}}$ reference points,
\begin{equation}
\epsilon_q=\|q_{\mathrm{pred}}-q_{\mathrm{ref}}\|_{2}\,/\,\|q_{\mathrm{ref}}\|_{2},
\label{eq:err}
\end{equation}
for each field $q$. Vorticity $\omega=\partial_xv-\partial_yu$ is never used in training; it is computed from the
predicted velocity on the reference grid. For the Kolmogorov flow we also compare the kinetic energy
$E=\tfrac12\langle|\bm u|^{2}\rangle$, where $\langle\cdot\rangle$ is the spatial mean. During
training, accuracy is monitored on fixed unlabelled points (20\,000 space-time points for the cylinder, 30\,000 fluid
points for the hill); the monitoring time is excluded from the reported cost. Table~\ref{tab:comparison} summarizes the
accuracy and the cost of both networks on the three flows.

\begin{table*}[!t]
\caption{\cv\ against the single-angle, $Z$-read-out \hq\ at equal parameter count, circuit, and training budget.
Relative $L^{2}$ errors (\%) over all reference points; for Kolmogorov flow at the times indicated, together with the
relative error (\%) of the kinetic energy (KE) at $t=2$. Val.: final velocity error on the
unlabelled monitoring points; $t_{\mathrm{HQ}}$: training time needed to reach the final monitoring error of the
\hq. Time excludes compilation and monitoring; ms/step refers to Adam (cylinder, hill) or AdamW (Kolmogorov) on two
T4 GPUs. Bold: better value.}
\label{tab:comparison}
\begin{ruledtabular}
\begin{tabular}{lccccccccc}
\multicolumn{10}{l}{\emph{Cylinder wake, $\Rey=100$, 0.5\% of the space-time samples labelled}}\\
Model & $u$ & $v$ & $p$ & $\omega$ & Val. & $St$ & $t_{\mathrm{HQ}}$ (min) & Time (min) & ms/step \\
\hline
\hq  & 3.06 & 6.51 & 11.7 & 28.8 & 3.18 & 0.1693 & 17.7 & \textbf{17.7} & \textbf{22.4} \\
\cv  & \textbf{0.204} & \textbf{1.03} & \textbf{0.585} & \textbf{1.74} & \textbf{0.377} & \textbf{0.1694} & \textbf{1.5} & 36.6 & 43.4 \\[3pt]
\multicolumn{10}{l}{\emph{Periodic hill, $\Rey_H=5600$, 4.1\% of the DNS points labelled}}\\
Model & $U$ & $V$ & $P$ & $\overline{u'u'}$ & $\overline{u'v'}$ & $\overline{v'v'}$ & $\omega$ & Time (min) & ms/step \\
\hline
\hq  & 1.34 & 5.01 & 2.02 & 3.23 & 5.48 & 4.52 & 12.4 & \textbf{22.0} & \textbf{33.6} \\
\cv  & \textbf{0.260} & \textbf{2.21} & \textbf{0.599} & \textbf{0.962} & \textbf{0.952} & \textbf{0.501} & \textbf{3.95} & 61.1 & 74.6 \\[3pt]
\multicolumn{10}{l}{\emph{Kolmogorov flow, $\Rey=10^{6}$, 10\% of the grid points labelled}}\\
Model & $u$, $t=0.5$ & $u$, $t=1$ & $u$, $t=1.5$ & $u$, $t=2$ & $v$, $t=2$ & $\omega$, $t=2$ & KE & Time (h) & ms/step \\
\hline
\hq  & 3.66 & 3.18 & 3.64 & 3.93 & 5.45 & 58.2 & $+0.14$ & \textbf{1.78} & \textbf{32.1} \\
\cv  & \textbf{0.610} & \textbf{0.957} & \textbf{1.24} & \textbf{1.39} & \textbf{1.88} & \textbf{26.1} & $\bm{-0.09}$ & 2.89 & 52.1 \\
\end{tabular}
\end{ruledtabular}
\end{table*}

\subsection{Laminar wake, \texorpdfstring{$\Rey=100$}{Re=100}}
\label{sec:cylinder}
We use the cylinder-wake data of Ref.~\cite{raissi2019pinn}: 5000 points in the window $x\in[1,8]$, $y\in[-2,2]$ behind
the cylinder at 200 instants ($\Delta t=0.1$), with $\nu=0.01$. Of the $10^{6}$ space-time values, 5000 randomly drawn
samples ($0.5\%$) are labelled with $(u,v,p)$; the rest serve only for testing.

\begin{figure*}[t]
\centering
\includegraphics{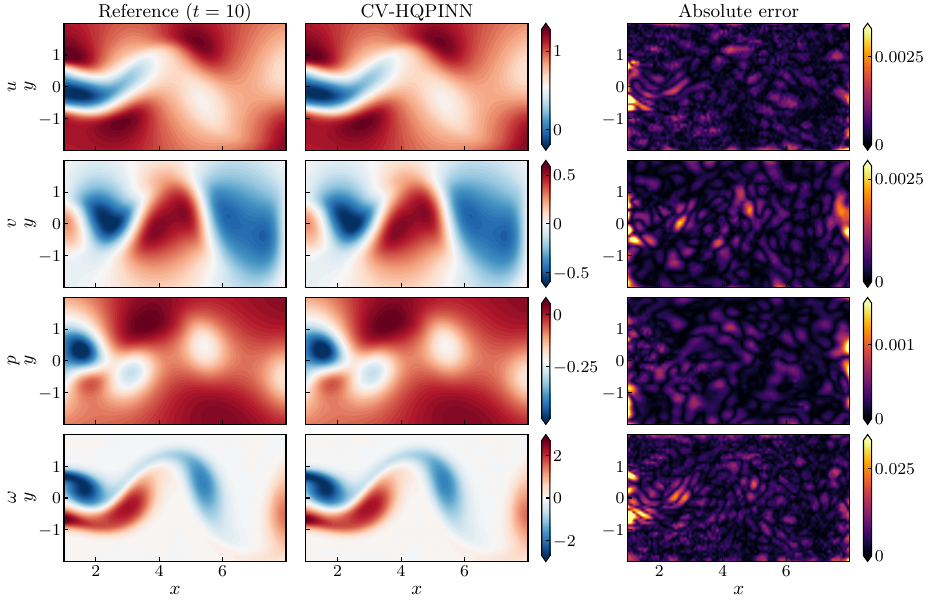}
\caption{Cylinder wake at $t=10$, reconstructed by the \cv\ from $0.5\%$ of the space-time samples: reference
(left), prediction (centre), and absolute error (right) for $u$, $v$, $p$, and the vorticity $\omega$, which is not used
in training.}
\label{fig:cv_cyl}
\end{figure*}

Figure~\ref{fig:cv_cyl} shows the complete \cv\ reconstruction at $t=10$. The predicted velocity, pressure, and
vorticity are indistinguishable from the reference at plotting resolution. The absolute error is below $3\times10^{-3}$
for $u$, $v$, and $p$ and below $3\times10^{-2}$ for $\omega$, against vorticity peaks above 2, and it has no coherent
structure, so that the vortex street, its phase, and the pressure minima in the vortex cores are all recovered from the
sparse samples.

\begin{figure*}[t]
\centering
\includegraphics{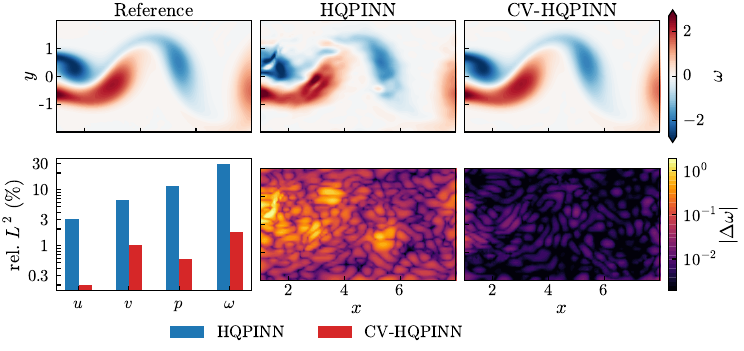}
\caption{Cylinder wake at $t=10$. Top: vorticity of the reference, the \hq, and the \cv. Bottom: relative errors of all
fields (left) and absolute vorticity error on a common logarithmic scale.}
\label{fig:cyl_fields}
\end{figure*}

\begin{figure*}[t]
\centering
\includegraphics{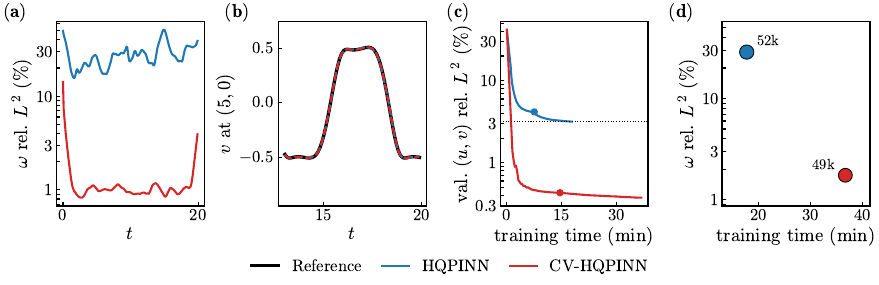}
\caption{Cylinder wake. (a) Vorticity error of each snapshot. (b) Transverse velocity at the probe $(5,0)$ over the
last shedding cycles. (c) Velocity error on unlabelled points during training; dots mark the switch from Adam to
L-BFGS, and the dotted line the final \hq\ error. (d) Final vorticity error against total training time, labelled with
the number of parameters.}
\label{fig:cyl_cost}
\end{figure*}

Both networks recover the shedding frequency ($St=0.1694$), but only the \cv\ reproduces the near wake
(Fig.~\ref{fig:cyl_fields}). The \hq\ distorts the vortices behind the cylinder, and its error map is large everywhere.
With 7\% fewer parameters, the \cv\ lowers the error 15-fold for $u$, 6-fold for $v$, 20-fold for $p$, and 16-fold for
$\omega$. The pressure, which enters the residual only through its gradient, is recovered to $0.59\%$. Over the record
the vorticity error of the \cv\ is about $1\%$ per snapshot, rising only at the first and last instants, where the
residual constrains the solution from one side (Fig.~\ref{fig:cyl_cost}a); that of the \hq\ fluctuates between 15\% and
45\%. The difference is not a matter of training time. The \cv\ passes the final \hq\ error within its first 500 Adam
steps (1.5~min), twelve times sooner than the \hq\ itself, and is at $0.42\%$, a factor of 7.6 lower, when the \hq\ stops
after $17.7$~min (Fig.~\ref{fig:cyl_cost}c).

\subsection{Separated mean flow over periodic hills, \texorpdfstring{$\Rey_H=5600$}{ReH=5600}}
\label{sec:hill}
The second case is the flow over periodic hills of height $H$ in a domain of length $9H$ and height $3.036H$, with
the DNS of Xiao \emph{et al.}~\cite{xiao2020hills} for the baseline geometry of the family of Breuer
\emph{et al.}~\cite{breuer2009}. Following Ref.~\cite{yazdani2024}, 5000 random DNS points ($4.1\%$ of the 120\,562
fluid points) are labelled with the mean velocity, mean pressure, and three Reynolds stresses. Equation~\eqref{eq:rans}
with $\nu=1/5600$ is imposed, and $K$ is a free parameter initialized at zero.

\begin{figure*}[t]
\centering
\includegraphics{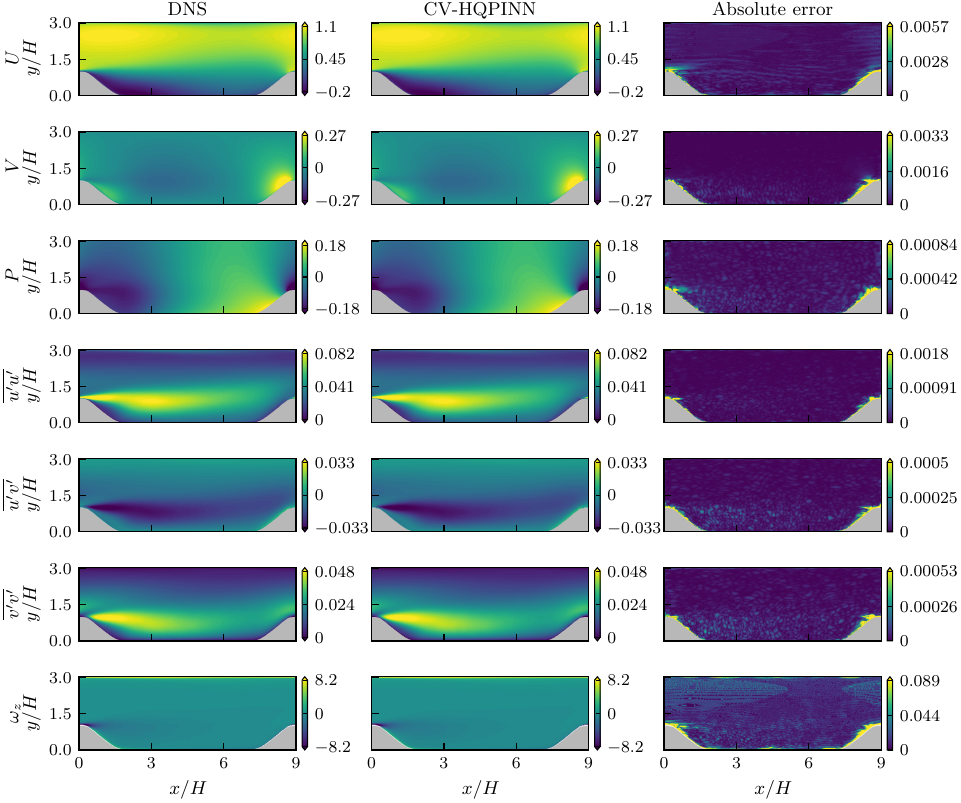}
\caption{Periodic hill at $\Rey_H=5600$, reconstructed by the \cv\ from 5000 DNS points: DNS~\cite{xiao2020hills}
(left), prediction (centre), and absolute error (right) for the mean velocity, pressure, the three Reynolds stresses,
and the mean vorticity $\omega_z$, which is not used in training.}
\label{fig:cv_hill}
\end{figure*}

\begin{figure*}[t]
\centering
\includegraphics{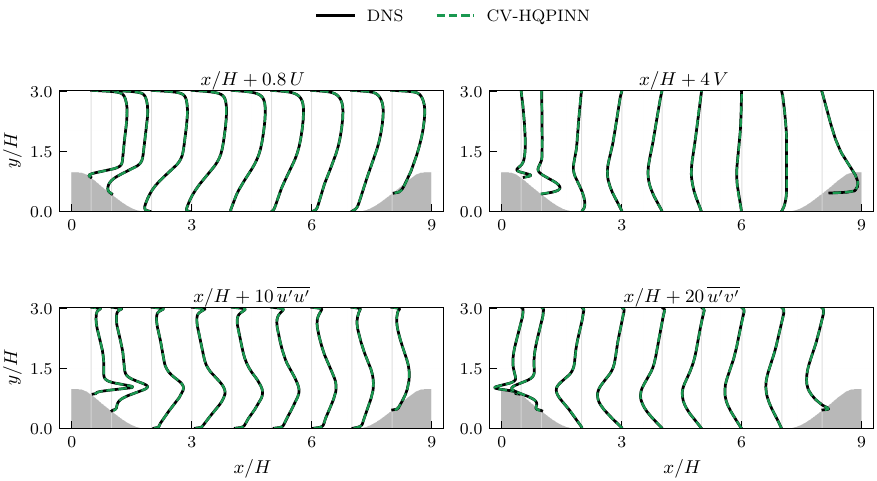}
\caption{Periodic hill. Profiles of $U$, $V$, $\overline{u'u'}$, and $\overline{u'v'}$ from the \cv\ (dashed) and the
DNS (solid) at $x/H=0.5,1,2,\dots,8$, offset by the station position and scaled as indicated.}
\label{fig:cv_hill_profiles}
\end{figure*}

Figure~\ref{fig:cv_hill} shows all fields reconstructed by the \cv. The shear layer that separates from the hill
crest, the recirculation region, and the bands of high $\overline{u'u'}$ and $\overline{v'v'}$ along the shear layer are
reproduced. The errors are uniformly small in the bulk and concentrate in thin layers along the curved lower wall,
where the gradients are largest and the random samples are relatively sparse. The profiles at nine stations
(Fig.~\ref{fig:cv_hill_profiles}) coincide with the DNS, including the reversed flow behind the crest and the near-wall
peaks of $\overline{u'u'}$ and $\overline{u'v'}$, the quantities that Reynolds-averaged closures most often miss in this
flow~\cite{yazdani2024}.

\begin{figure*}[t]
\centering
\includegraphics{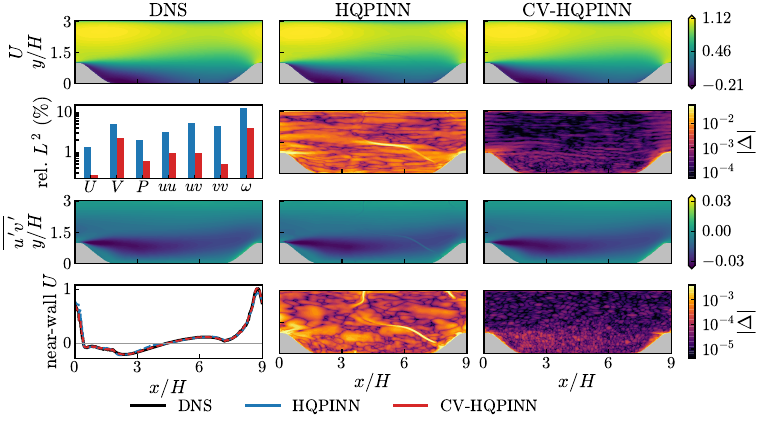}
\caption{Periodic hill. Rows 1 and 3: mean streamwise velocity $U$ and Reynolds shear stress $\overline{u'v'}$ of the
DNS~\cite{xiao2020hills}, the \hq, and the \cv. Rows 2 and 4: absolute errors on a logarithmic scale; the first column
gives the relative errors of all fields and the streamwise velocity three grid points above the lower wall.}
\label{fig:hill_fields}
\end{figure*}

\begin{figure*}[t]
\centering
\includegraphics{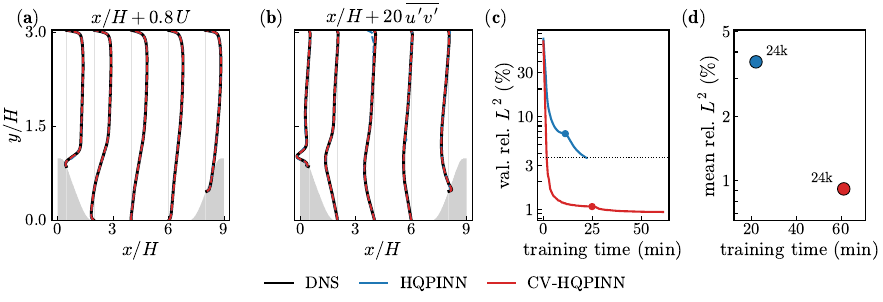}
\caption{Periodic hill. Profiles of (a) $U$ and (b) $\overline{u'v'}$ at five stations; solid: DNS, dashed: networks.
(c) Mean relative error of the six fields on unlabelled points during training. (d) Final mean error against total
training time.}
\label{fig:hill_cost}
\end{figure*}

The \cv\ is more accurate for every field (Table~\ref{tab:comparison}): by a factor of $2.3$ for $V$, $3.1$--$3.4$ for $P$,
$\overline{u'u'}$, and $\omega$, $5.2$ for $U$, $5.8$ for $\overline{u'v'}$, and $9.0$ for $\overline{v'v'}$. Averaged over
the six reconstructed fields the error falls from $3.60\%$ to $0.913\%$. The \hq\ error maps carry streaks across the
domain and along the curved lower wall (Fig.~\ref{fig:hill_fields}), and its stress profiles depart from the DNS at
several stations (Fig.~\ref{fig:hill_cost}b). The \cv\ reproduces the shear layer that separates from the crest, the
recirculation region, and the near-wall velocity along the whole lower wall. Both networks place separation and
reattachment within one grid spacing of the DNS ($x_s=0.40H$, $x_r=4.43H$), but the learned driving gradient is markedly
closer for the \cv\ ($K=0.01089$, $2.8\%$ below the DNS value $0.0112$) than for the \hq\ ($K=0.01051$, $6.2\%$ below).
$K$ is never labelled; it balances the wall friction and the net Reynolds-stress flux over one period, so its recovery
is an integral test of the reconstructed stresses away from the sampled points. For context, a physics-informed network
that infers the coefficients of the $k$-$\omega$ model from the same number of DNS points reported errors of
$1.47\%$, $9.73\%$, and $3.62\%$ for $U$, $V$, and $P$~\cite{yazdani2024}; that study addresses a different closure
problem, so the comparison indicates the level of accuracy only. The \cv\ reaches the final \hq\ error after 2.2~min,
ten times sooner, and is 3.3 times more accurate when the \hq\ finishes (Fig.~\ref{fig:hill_cost}c).

\subsection{Two-dimensional Kolmogorov turbulence, \texorpdfstring{$\Rey=10^{6}$}{Re=1e6}}
\label{sec:kolmogorov}
The last case is the turbulent Kolmogorov flow of Ref.~\cite{wang2025turbulence}: Eq.~\eqref{eq:ns} on $[0,1]^{2}$ with
periodic boundaries, forcing $\bm f=(0.1\sin4\pi y,0)$, and $\nu=10^{-6}$, a standard test case for two-dimensional
turbulence~\cite{platt1991,chandler2013,kochkov2021}. The reference is a pseudo-spectral direct numerical simulation
(DNS) on a $2048^{2}$ grid, described in Appendix~\ref{app:kf}, started from a random initial field with kinetic energy
$0.0255$, close to Ref.~\cite{wang2025turbulence}. Both networks receive $u$ and $v$ at a random 10\% of the $256^{2}$
grid points every $0.01$ time units ($1.31\times10^{6}$ samples); 90\% of the grid points are never seen.

\begin{figure*}[t]
\centering
\includegraphics{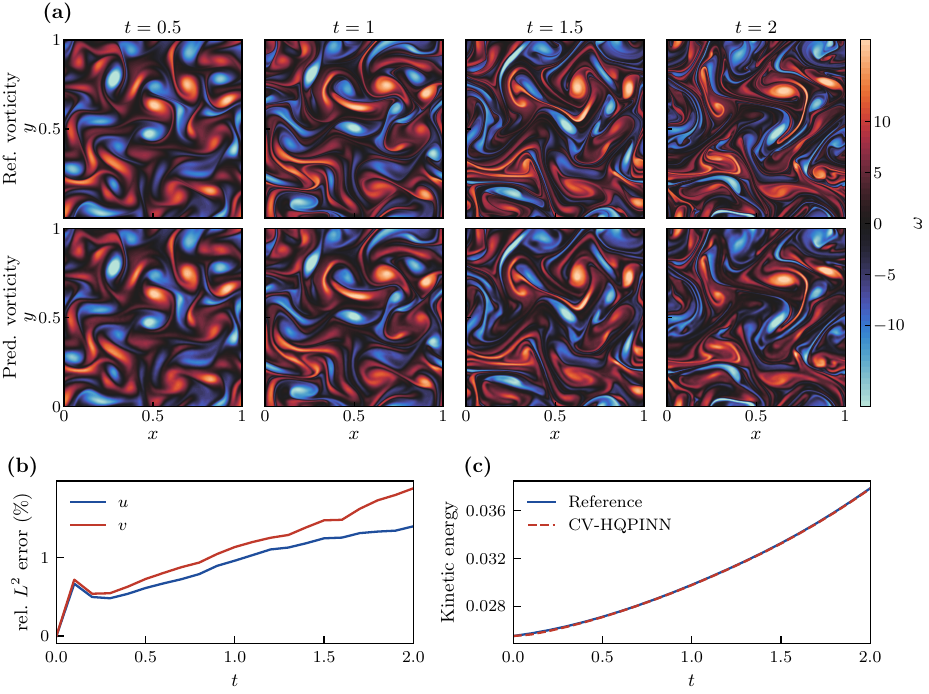}
\caption{Kolmogorov flow at $\Rey=10^{6}$ reconstructed by the \cv\ from velocity measurements at 10\% of the grid
points. (a) Vorticity of the DNS (top) and the prediction (bottom) at four times. (b) Relative $L^{2}$ error of $u$ and
$v$. (c) Kinetic energy of the DNS and the prediction.}
\label{fig:cv_kf}
\end{figure*}

Figure~\ref{fig:cv_kf} shows the \cv\ reconstruction over the whole interval. The predicted vorticity reproduces the
position, shape, and sign of every coherent vortex and of the filaments that connect them up to $t=2$; thin filaments
formed after $t\approx1.5$ appear smoothed. The velocity error stays below $2\%$ for both components, and the kinetic
energy is indistinguishable from that of the DNS over the whole interval.

\begin{figure*}[t]
\centering
\includegraphics{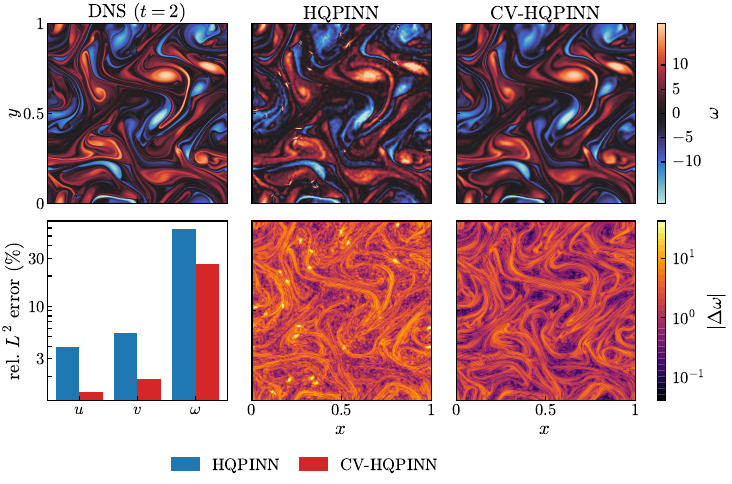}
\caption{Kolmogorov flow at $t=2$. Top: vorticity of the DNS, the \hq, and the \cv. Bottom: relative $L^{2}$ errors of
$u$, $v$, and $\omega$ (left) and absolute vorticity error on a common logarithmic scale.}
\label{fig:kf_fields}
\end{figure*}

\begin{figure*}[t]
\centering
\includegraphics{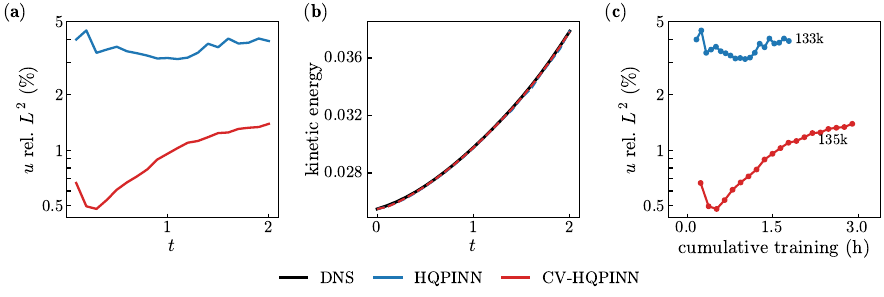}
\caption{Kolmogorov flow. (a) Relative error of $u$ and (b) kinetic energy against time. (c) Error of $u$ at the end of
each window against the cumulative training time needed to reach that window, labelled with the number of parameters.}
\label{fig:kf_cost}
\end{figure*}

Against the baseline the difference is qualitative (Fig.~\ref{fig:kf_fields}). The velocity error of the \cv\ grows
slowly, from $0.66\%$ after the first window to $0.96\%$ at $t=1$ and $1.39\%$ at $t=2$, and its kinetic energy stays
within $0.35\%$ of the DNS throughout (Fig.~\ref{fig:kf_cost}). The \hq\ remains at a velocity error of $3$--$4\%$ from
the first window on, and averaged over time the \cv\ error is lower by a factor of $3.8$ for $u$ and $v$ and $3.4$ for
$\omega$.

The training record explains the failure of the baseline. At the end of every window the momentum residuals of the
\hq\ are still $0.3$--$0.6$, two to three orders of magnitude above those of the \cv. The causal weights of the later
sub-intervals therefore remain zero, the residual barely enters the loss, and the network interpolates the sparse
data instead of solving the equations. Its vorticity carries isolated spurious spots (Fig.~\ref{fig:kf_fields}), and
its velocity error does not decrease from one window to the next (Fig.~\ref{fig:kf_cost}a).

The remaining error of the \cv\ sits in the small scales. The vorticity, which weights them most, has an error of
$26\%$ at $t=2$, against $1.4\%$ for the velocity, and the error map of Fig.~\ref{fig:kf_fields} is concentrated along
the thinnest filaments. The 128 Fourier wave vectors, drawn with standard deviation 6, have a median magnitude of 8 and a
maximum of 17, which limits the resolution of these filaments; a wider feature band is the natural remedy.

\begin{figure}[!htb]
\centering
\includegraphics{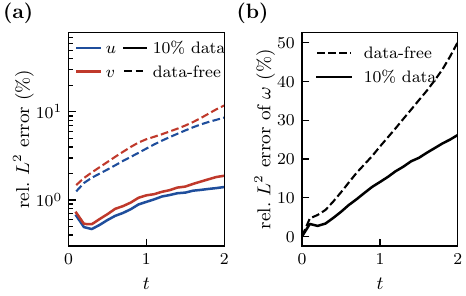}
\caption{Kolmogorov flow, \cv: effect of the sparse data. Dashed: time marching from the initial field alone; solid:
the same network and training with 10\% sparse velocity data. (a) Velocity error and (b) vorticity error.}
\label{fig:kf_ablation}
\end{figure}

To separate the role of the data from that of the network, Fig.~\ref{fig:kf_ablation} compares the \cv\ with and
without measurements. Without data, the same network and schedule start from a velocity error of $1.25\%$ after one
window, which grows to $3.8\%$ at $t=1$ and to $8.6\%$ ($u$) and $11.8\%$ ($v$) at $t=2$. The growth comes from the
hand-over between windows: each window inherits the error of the field passed from the previous one, which adds
$0.2$--$0.5\%$ per window at our budget. The sparse data remove most of it, reducing the velocity error at $t=2$ sixfold
and the vorticity error by half. The independent supervised run of Fig.~\ref{fig:kf_ablation} gives $1.40\%$ at $t=2$,
against $1.39\%$ in Table~\ref{tab:comparison}. The vorticity error is reduced but not removed
(Fig.~\ref{fig:kf_ablation}b), so it is set by the resolution of the features rather than by the information available.

\subsection{Accuracy for the training time spent}
\label{sec:cost}
The \cv\ costs $1.6$--$2.2$ times as much as the \hq\ per step, and its training takes $1.6$--$2.8$ times longer
(Table~\ref{tab:comparison}). The extra cost comes from the complex trunk, the second encoding angle, and the three-axis
read-out, all of which are differentiated twice in the residual. It is repaid many times. On the wake and the hill the
\cv\ reaches the final accuracy of the \hq\ ten to twelve times sooner and is $3.3$--$7.6$ times more accurate at the
moment the \hq\ finishes (Figs.~\ref{fig:cyl_cost}c and~\ref{fig:hill_cost}c). On the turbulent flow, extra training
cannot close the gap, because the \hq\ does not reduce the residual (Fig.~\ref{fig:kf_cost}c). All runs fit in two
15-GB GPUs and finish within 37~min (wake), 61~min (hill), and 2.9~h (turbulence).

\section{Discussion}
\label{sec:discussion}
\emph{Why the complex design helps.} Three properties of the \hq\ limit it, and the \cv\ removes each. First, the \hq\
predicts every field from six numbers in $[-1,1]$, so that the six outputs of the hill or the strong gradients of a
turbulent field must pass through a six-dimensional bottleneck; in the \cv\ the trunk features bypass the circuit and the
head reads the circuit and the trunk together [Eq.~\eqref{eq:head}]. Second, a single $R_Y$ angle moves a qubit along a
one-dimensional arc of the Bloch sphere, whereas two angles reach a two-dimensional region [Eq.~\eqref{eq:bloch}], so
each qubit carries more information about the input. Third, a $Z$ measurement discards the azimuthal phase of each
qubit; the complex read-out $\langle X\rangle+i\langle Y\rangle$ retains it and matches the complex trunk, in which a
single weight rotates and scales an oscillatory mode. The circuit is used by the trained \cv: setting its read-out to
zero in the hill network raises the mean error of the six fields on unlabelled points from $0.93\%$ to $15.7\%$. Because
the circuit output is a truncated Fourier series in the encoding angles~\cite{schuld2021fourier}, two angles per qubit
and three read-out axes also enlarge the set of frequencies and phases available to the head. Training was stable in all
cases with ordinary initializations; small circuit parameters keep $U(\bm\phi)$ close to the identity at the start,
which avoids the flat landscapes associated with deep random circuits~\cite{mcclean2018barren}.

\emph{Toward hardware execution.} The circuit fits on present NISQ processors (Sec.~\ref{sec:hardware}), but two steps
separate the present simulations from execution on hardware. The Bloch read-out would be estimated from a finite number
of shots, and the input derivatives of the residual would require parameter-shift evaluations whose number grows with the
number of encoding angles and with the derivative order~\cite{schuld2019gradients,pisnoy2026pinnacle}. The present
results, obtained by exact simulation, therefore establish the accuracy of the function class rather than its execution
cost on hardware. Variational training is known to absorb systematic errors of the device to some
extent~\cite{panichi2026qpinn,cerezo2021vqa}; whether this holds for the transverse read-out of the \cv\ is an open
question.

\emph{Limitations.} The comparison is within the class of hybrid networks; we do not claim an advantage of the quantum
layer over classical networks, which would require a separate study at matched cost. The three ingredients of the \cv\
were tested jointly, so their individual contributions remain to be quantified. The circuit was simulated without noise.
Finally, the turbulent case is a reconstruction with sparse measurements that are dense in time, not a data-free
prediction, and its small-scale fidelity is limited by the Fourier band of the features.

\makeatletter
\def\section{\@startsection{section}{1}{\z@}{0.8cm}{0.5cm}{\normalfont\small\bfseries\centering}}%
\makeatother
\setlength{\parskip}{0pt}
\section{Conclusions}
\label{sec:conclusions}
We have demonstrated that the encoding and read-out geometry of a hybrid quantum-classical physics-informed network
determines whether it can reconstruct incompressible flows from sparse measurements to useful accuracy. Mapping complex
hidden units to two rotation angles per qubit, reading every qubit along three Bloch axes, and placing the circuit as a
residual branch of a complex trunk lowers the error of the prevailing single-angle, $Z$-read-out design three- to
eightfold at an equal number of trainable parameters, the same circuit, and the same training budget: to $0.38\%$ in
velocity for a laminar wake from $0.5\%$ of the data, to $0.91\%$ on average for six Reynolds-averaged fields of a
separated flow, with the unmeasured driving gradient within $3\%$, and to $1.4\%$ at $t=2$ for two-dimensional
turbulence at $\Rey=10^{6}$, where the baseline fails to satisfy the equations. The circuit needs six qubits, at most
18 CNOT gates, and three measurement settings, and each reconstruction trains on two commodity GPUs in under three hours.

Although our experiments were conducted by exact simulation of the circuit, the architecture is designed with hardware
in mind: the read-out needs no more measurement settings than the number of Pauli axes, and the circuit depth is small.
Deploying the \cv\ on quantum hardware will require shot-efficient estimates of the input derivatives and a
characterization of the effect of noise on the transverse read-out. Natural next steps are reconstruction from
experimental particle-image-velocimetry data, a wider Fourier band for the small scales of turbulence, separate
ablations of the three ingredients, and noisy simulations with device-calibrated error models. With such advances,
complex Bloch-sphere encodings may become a practical route for hybrid quantum-classical networks in flow diagnostics
and data assimilation.

\begin{acknowledgments}
We thank the authors of Refs.~\cite{raissi2019pinn,xiao2020hills} for making their data publicly available.
Computations were performed on the Kaggle platform.
\end{acknowledgments}

\section*{Data availability}
The cylinder-wake and periodic-hill data are publicly available from Refs.~\cite{raissi2019pinn,xiao2020hills}. The code is
openly available at \url{https://github.com/BiswanathB/CV-HQPINN}: one notebook per flow that obtains the data,
trains both networks with the settings of Table~\ref{tab:hyper}, and reproduces all results.

\appendix

\section{Hyperparameters}
\label{app:hyper}
Table~\ref{tab:hyper} lists the hyperparameters of the three cases. The \cv\ and the \hq\ share every entry except the
trunk width. Classical weights are initialized with the Glorot uniform distribution, with the residual blocks scaled by $0.5$ and the head by $0.1$ ($0.05$ for the Kolmogorov flow); biases are initialized at zero. All runs use the random seed 0, so that the labelled
samples, the Fourier frequencies, and the collocation sequence are identical for both networks.

\begin{table}[!htb]
\caption{Hyperparameters of the three reconstructions. Widths: complex (\cv) / real (\hq); LR: learning rate,
decayed exponentially for the cylinder and the hill; A+L: Adam followed by L-BFGS-B; SF: schedule-free AdamW; GN: gradient-norm balancing.}
\label{tab:hyper}
\begin{ruledtabular}
\begin{tabular}{lccc}
 & Cylinder & Hill & Kolmogorov \\
\hline
Qubits $n$ / layers $L$ & 6 / 2 & 6 / 3 & 6 / 2 \\
Circuit parameters & 36 & 54 & 36 \\
Residual blocks & 2 & 2 & 2 \\
Width (CV / HQ) & 80 / 108 & 60 / 80 & 128 / 200 \\
Fourier features & $2\times64$ & $2\times32$ & 128 $\bm k_j$ \\
Feature scales & 1, 4 & 1, 4 & $\sigma_k=6$ \\
Labelled samples & 5000 & 5000 & 1.31M \\
Data batch & 5000 & 5000 & 8192 \\
Collocation batch & 8192 & 32\,768 & 8192 \\
L-BFGS points & 20\,000 & 49\,152 & -- \\
IC batch & -- & -- & 4096 \\
Optimizer & A+L & A+L & SF \\
LR ($10^{-3}$) & $2\to0.02$ & $2\to0.02$ & 1 \\
Adam / L-BFGS & 20k / 5k & 20k / 5k & -- \\
Windows $\times$ steps & -- & -- & $20\times10$k \\
Loss weights & 1, 1 & 1, 1 & GN \\
Causal intervals $M$ & -- & -- & 16 \\
\end{tabular}
\end{ruledtabular}
\end{table}

\section{Reference solution of the Kolmogorov flow}
\label{app:kf}
The reference is computed by a pseudo-spectral solver for the vorticity form of Eq.~\eqref{eq:ns} on a $2048^{2}$ grid
with $2/3$ dealiasing and integrating-factor fourth-order Runge-Kutta time stepping at a Courant number of $0.4$. The
initial vorticity is a seeded random field whose spectral peak is tuned by bisection so that its kinetic energy,
$0.0255$, is close to that of Ref.~\cite{wang2025turbulence}. The sparse velocity samples are taken from the DNS every
$0.01$ time units, and full fields are stored every $0.1$ time units and compared with the networks on a $256^{2}$ grid obtained by spectral truncation.

%

\end{document}